%% file: main.tex
\documentclass[
 reprint,            %
 superscriptaddress,
 nofootinbib,
 amsmath,amssymb,
 aps,
 floatfix,
 prx
]{revtex4-2}
\usepackage{graphicx} %
\usepackage{array}
\usepackage{bm}
\usepackage{float,slashed}
\usepackage{braket,commath}
\usepackage{subcaption}
\usepackage[group-separator={,}]{siunitx}
\usepackage{dcolumn}
\usepackage{multirow}
\usepackage{stackengine}
\usepackage{booktabs}
\usepackage{graphicx}
\usepackage{cancel}
\usepackage[normalem]{ulem}
\usepackage{mathrsfs}
\usepackage[title]{appendix}
\usepackage{booktabs} 
\usepackage{amssymb} 
\usepackage{acronym}
\usepackage{hyperref}
\usepackage{threeparttable}
\usepackage{xspace}
\usepackage{lineno}
\usepackage{defs}
\usepackage{orcidlink}

\begin{document}

\title{Agentic AI for Automated Foundation Model Analysis in HEP}

\author{Owen Huang$^{*}$}
\affiliation{University of Washington, Seattle, WA, USA}

\author{Qibin Liu$^{\dagger}$}
\affiliation{SLAC National Accelerator Laboratory, Menlo Park, CA, USA}

\author{Yulei Zhang}
\affiliation{University of Washington, Seattle, WA, USA}

\author{Yuan-Tang Chou}
\affiliation{National Tsing Hua University, Hsinchu, Taiwan}

\author{Shih-Chieh Hsu}
\affiliation{University of Washington, Seattle, WA, USA}

\author{Yue Xu$^{*,\dagger}$}
\affiliation{University of Washington, Seattle, WA, USA}

\date{\today}

\begin{abstract}
\loadacronyms

The combination of large language model (LLM) agents and physics
foundation models (FMs) opens up a new paradigm for particle physics
analyses, bringing together the diversity of scientific objectives
expressed in natural language and a unified representation of particle
collisions learned from data.
We realise this paradigm in \eveagent{}, a structured framework in which
agents formulate human-readable analysis strategies and adapt a physics
FM to the scientific task at hand.
The workflow automates the technically demanding steps of FM application,
including data preparation, task-specific model configuration, fine-tuning,
and physics inference, while preserving physicist control through explicit
analysis plans and independent review, with a persistent knowledge base
supporting knowledge reuse across analyses.
Using \EveNet as the FM, we demonstrate both the ability to reproduce
an established analysis of quantum correlations in dileptonic $\ttbar$
production and the applicability of the same methodology to a new
search for physics beyond the Standard Model, encompassing the entire
analysis chain from signal sample generation to expected exclusion limits.
This approach enables physicists to exploit the generality of physics
FMs across diverse scientific objectives without manually developing
dedicated machine learning workflows for each analysis.

\end{abstract}

\maketitle
\begingroup
\renewcommand{\thefootnote}{\fnsymbol{footnote}}
\footnotetext[1]{These authors contributed equally to this work.}
\footnotetext[2]{Corresponding authors:
  \href{mailto:qibin@slac.stanford.edu}{qibin@slac.stanford.edu},
  \href{mailto:yuexu12@uw.edu}{yuexu12@uw.edu}}
\endgroup
\newpage

\input{tex/introduction}

\input{tex/framework}

\input{tex/ttbar}
\input{tex/BSM}

\input{tex/conclusion}

\appendix
\onecolumngrid
\input{tex/app_prompt}

\end{document}

%% file: tex/introduction.tex
\section{Introduction}
\label{sec:introduction}
Particle collisions offer a unique window into the fundamental laws of
nature, from precision tests of elementary particle interactions to the
exploration of quantum phenomena and the search for new physics.
Despite their complexity, collision events are governed by common
underlying physical principles, motivating the learning of unified
representations across physics processes.
The scientific objectives, in contrast, are highly diverse, requiring
different reconstruction strategies, analysis methodologies, and statistical
interpretations.
Connecting a common representation of particle collisions to these diverse
objectives through a human-readable interface offers an opportunity to
transform how physics analyses are designed and conducted.

Recent advances in large language models (LLMs) have introduced a new
dimension of generality to scientific computing through their ability to
interpret scientific objectives, reason over domain knowledge, and
orchestrate computational tools.
In high-energy physics (HEP), LLM-based agents have demonstrated their capabilities in physics
measurements and data analysis~\cite{AgentsDiscovery,LLMHEP,JFC,Badea,DrSai},
as well as in simulation and analysis
workflows~\cite{ColliderAgent,AgentRivet,MadAgents,MadRecast}.
Related studies have addressed workflow reliability, physicist oversight,
and scientific reproducibility~\cite{HEPTAPOD,SHARP,Harness,ColliderBench}.
Despite this progress, translating scientific reasoning into effective
computational solutions often requires the development and optimisation
of analysis-specific algorithms and machine learning models.
Equipping agents with reusable capabilities learned directly from physics
data offers an opportunity to make this process more systematic and efficient.

Physics foundation models (FMs) offer such capabilities through
transferable representations learned from particle collision data, with
recent developments spanning jet-level tasks~\cite{OmniJet,HEPJEPA,OmniLearned},
complete collision events~\cite{EveNet,OmniX}, and multiple representations
of detector and reconstructed information~\cite{PromptingPhysics}.
However, generality at the representation level does not necessarily
translate into flexibility at the analysis level.
Adapting the increasingly rich capabilities of physics FMs to specific
scientific objectives requires specialised expertise in task formulation,
data preparation, model configuration, and fine-tuning.
This technical complexity remains a barrier to their widespread application
across diverse physics analyses.

\begin{figure*}[t]
    \centering
    \includegraphics[width=0.8\textwidth]{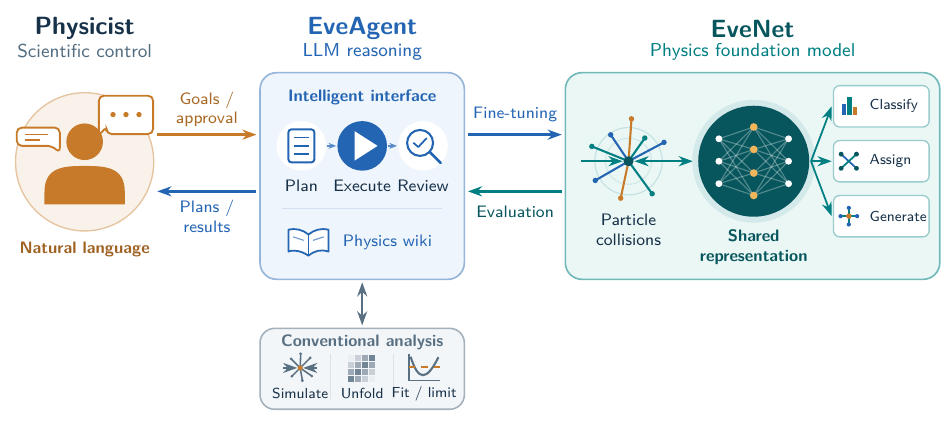}
    \caption{
        Overview of the \eveagent{} framework.
        LLM agents bridge diverse physics objectives expressed in natural
        language with the unified representations of particle collisions
        learned by a physics foundation model (FM).
        The agents formulate human-readable analysis strategies, coordinate
        task-specific FM adaptation and conventional physics analysis tools,
        and interpret the resulting physics observables.
        The physicist retains control over the analysis methodology through
        iterative refinement and approval of the analysis plan.
        A persistent knowledge base supports knowledge reuse across analyses.
    }
    \label{fig:architecture}
\end{figure*}

In this work, we present \eveagent{}, a physics analysis framework that
brings together LLM agents and physics FMs to address these complementary
challenges, as illustrated in Fig.~\ref{fig:architecture}.
The agent connects scientific objectives to the learned representations
of the FM, translating physics questions into computational tasks and
presenting analysis strategies and results in a human-readable form.
Rather than directly executing a natural-language request, the agent
first inspects the available data and model capabilities and formulates
an explicit analysis plan, specifying the event selections, model
components, training objectives, and downstream statistical procedures.
The physicist can iteratively refine the plan before approving its
execution, retaining control over scientific decisions without having
to manage the underlying technical operations.
Specialised agents then carry out the approved plan, combining FM
adaptation with conventional physics tools for simulation, observable
extraction, and statistical inference.
An independent reviewer audits the implementation and
recomputes the main physics observable, while the saved analysis code and
configurations support reproducibility.
A persistent knowledge base supports the reuse of physics knowledge and
established analysis procedures across applications.
Together, these components extend a general-purpose physics FM into a
system for conducting diverse analyses under explicit physicist control.

We demonstrate \eveagent{} using \EveNet, an event-level FM for collider
physics~\cite{EveNet}, in two complementary applications.
We first test the approach by reproducing an
analysis of quantum correlations in simulated dileptonic $\ttbar$
production, achieving results consistent with the \EveNet\ reference
study.
We then explore its applicability to a new search for physics beyond
the Standard Model (BSM), automating the entire analysis chain from
signal sample generation through \EveNet-based analysis to expected
$\CLs$ exclusion limits~\cite{ReadCLs,Cowan}.
Together, these studies illustrate how diverse scientific objectives
can be addressed through a common physics FM without requiring
physicists to manually develop and implement dedicated machine learning
workflows for each analysis.
By reducing the technical barriers to FM-based analyses while preserving
physicist control over the scientific methodology, this approach opens
up opportunities for more systematic exploration of the vast landscape
of physics processes and theoretical hypotheses at current and future
colliders.

%% file: tex/framework.tex
\section{EveAgent framework}
\label{sec:framework}

\begin{figure*}[t]
    \centering
    \includegraphics[width=\textwidth]
        {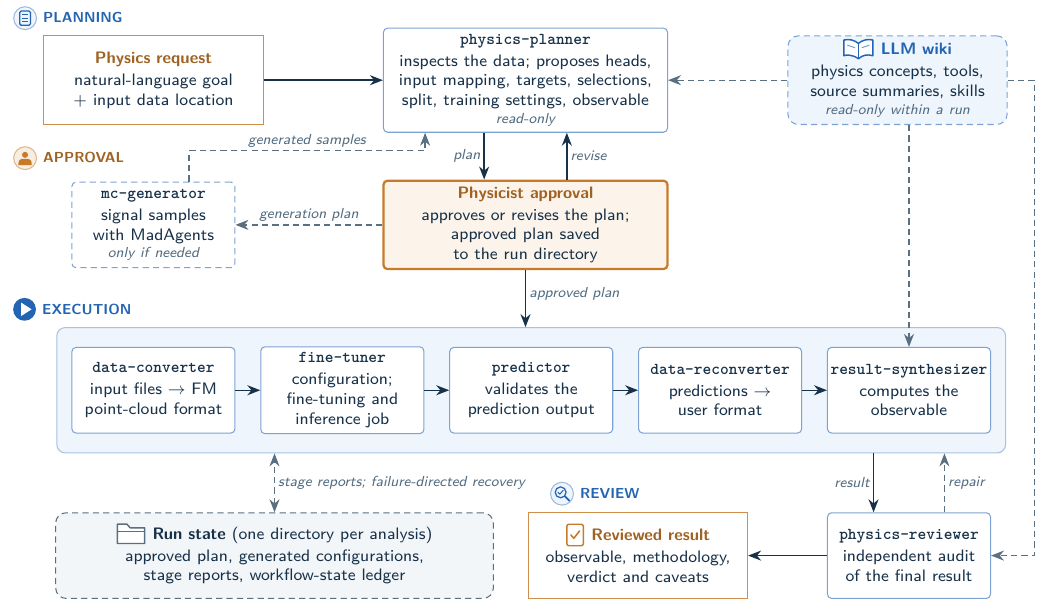}
    \caption{Overview of the \eveagent{} workflow.
        The \agent{physics-planner} translates the physics objective into an analysis
        strategy that specifies the application of the FM and the subsequent
        physics inference, drawing on the domain knowledge and reusable
        procedures maintained in the LLM wiki.
        The physicist reviews and refines the proposed plan before approving
        its execution by five specialised agents.
        An independent reviewer audits the resulting physics observable and
        refers identified implementation errors to the responsible stage
        for correction.
        When required, simulated samples are produced under a separately
        approved generation plan.
        Persistent analysis records support reproducibility and failure recovery,
        while the knowledge base remains reusable across analyses.
        Solid arrows indicate the analysis flow, and dashed arrows indicate
        information exchange and conditional procedures.}
    \label{fig:workflow}
\end{figure*}

\eveagent{} translates physics objectives expressed in natural language
into analysis strategies that exploit the capabilities of a pretrained
physics FM. By combining task-specific FM adaptation with conventional
physics analysis techniques, the framework connects the learned event
representations to the physics observables of interest. As shown in
Fig.~\ref{fig:workflow}, the workflow comprises three phases: analysis
planning with physicist approval, execution by specialised agents, and
independent review. If the required simulated samples are not available,
a separate generation step precedes analysis planning
(Sec.~\ref{sec:mcgen}).

Three principles guide the design of \eveagent{}. First, the scientific
methodology is defined in an explicit plan approved by the physicist,
rather than being determined implicitly during execution. Second, the
analysis is divided among specialised agents with distinct responsibilities
and validation checks, and the main physics observable is independently
recomputed. Third, reusable scientific knowledge is maintained separately
from the records of individual analyses, allowing knowledge to be shared
across applications while preserving the independence of individual runs.
The reference implementation uses Claude Code~\cite{ClaudeCode} to
coordinate agents with dedicated instructions and tools. The orchestrating
agent mediates all communication with the physicist.

\subsection{Analysis planning and physicist control}
\label{sec:planning}

The planning phase establishes how the capabilities of the FM can be
used to address a given physics objective. In this work, we use
\evenet{}~\cite{EveNet}, which represents a particle collision event as
a point cloud of reconstructed objects and encodes it with a pretrained
point--edge transformer. The model provides task-specific heads for
process classification, assignment of objects to their parent resonances,
segmentation, and the generation of undetected or visible particles.
The current implementation of \eveagent{} supports the classification,
assignment, and supervised-generation heads. A measurement involving the
kinematics of undetected particles may, for example, require a combination
of assignment and generation, whereas a search may use classification
to construct a discriminant for statistical inference. These applications
build on the same pretrained representation but require different
strategies for model adaptation and physics inference.

The \agent{physics-planner} formulates an analysis plan based on the
physics objective, the available data, and the knowledge base
(Sec.~\ref{sec:knowledge}). It selects the appropriate FM heads and
pretrained checkpoint, defines the training targets and mapping of
physics objects onto the FM input, and establishes the event selections,
sample normalisation, data partition, and fine-tuning and computing
settings. The plan also specifies the observable of interest and how it
is extracted from the FM predictions. The planner examines the available
physics quantities, object multiplicities, and validity of the training
targets, rather than relying solely on the description of the samples.
Undocumented conventions are investigated using the data, and any
inconsistencies or unresolved questions are presented to the physicist
with supporting evidence. No data are modified during planning.

The plan is presented in natural language, allowing the physicist to
scrutinise and iteratively refine the proposed methodology before approving
its execution. The approved plan is the authoritative specification of
the analysis. Executing agents may identify and report potential
methodological problems but may not change the prescribed methodology
on their own. Missing or ambiguous definitions, and changes to scientific
decisions such as the model heads, event selections, or observables,
require physicist approval. Only the minimum technical adjustments needed
to execute the approved plan, such as changes to computing resource
allocations, may be made without renewed approval and are explicitly
recorded. This separation allows the physicist to retain control over
the analysis without having to manage its technical implementation.

\subsection{Analysis execution}
\label{sec:execution}

Once the plan is approved, five specialised agents carry out the analysis
in sequence, each receiving the approved plan and the report from the
preceding stage. The \agent{data-converter} applies the event selections
and a reproducible data split, and prepares the samples for the FM.
The \agent{fine-tuner} configures and performs fine-tuning and inference,
assessing training convergence using the validation loss. The
\agent{predictor} validates the structure and content of the predictions,
while the \agent{data-reconverter} exports the predictions together with
the relevant truth-level information for subsequent physics analysis.
Finally, the \agent{result-synthesizer} combines the FM predictions with
the physics and statistical procedures specified in the plan to extract
the observable. It also evaluates task-specific performance measures,
such as object assignment efficiencies and agreement between predicted
and truth-level distributions.

Each agent is responsible for validating its own stage, allowing failures
to be investigated before they propagate through the analysis. The code used to extract the physics observable is retained with an entry script that regenerates every reported number, together with the model configurations and the provenance of the reported quantities, so that the results can be recomputed without further LLM intervention. The
execution phase thus covers both the adaptation of the FM and the
conventional analysis procedures required to obtain a physics result.

\subsection{Domain-specific treatment of physics analyses}
\label{sec:hep_specific}

While the organisation of the agentic workflow is broadly applicable,
its use in particle physics requires domain-specific knowledge and
procedures. In particular, generating collision samples, preparing and
normalising them for FM-based analyses, and interpreting the model
predictions involve physical conventions and constraints that must be
respected throughout the analysis. In \eveagent{}, these requirements
are incorporated into the agent instructions, dedicated physics tools,
and reusable analysis skills (Sec.~\ref{sec:knowledge}).

\subsubsection{Event generation}
\label{sec:mcgen}

When the required simulated samples are not available, as is typical of
a BSM search, the framework first formulates a separate generation plan.
The plan specifies the physics processes, generator and detector settings,
required event counts, and computational constraints, together with
available theoretical reference values such as cross sections and
resonance widths. It is subject to physicist approval before generation
begins.

The \agent{mc-generator} coordinates MadAgents~\cite{MadAgents}, a separate multi-agent system that operates \textsc{MadGraph5\_aMC@NLO}~\cite{MG5},
\textsc{Pythia}~8~\cite{Pythia8}, and
\textsc{Delphes}~\cite{Delphes}. Decisions made during generation are
restricted to the approved plan, and unresolved physics or resource
questions are referred to the physicist. The agent checks the delivered
event counts against the requested sample sizes, the cross sections
against the generator output, and the resonance widths and branching
fractions against available reference values. The cross sections and
numbers of generated events for each process are recorded in a sample
index for subsequent normalisation. The analysis plan is then formulated
using the generated samples and submitted for a second physicist approval.
This procedure integrates the generation of physics samples with the
FM-based analysis rather than restricting the framework to existing
datasets.

\subsubsection{Physics data processing and normalisation}
\label{sec:normalization}

Preparing collision data for an FM involves more than converting between
data formats. The definitions of reconstructed objects, event selections,
and training targets must be consistent with the physics objective and
with the input representation of the model. The mapping established in
the analysis plan is therefore applied and validated during data
preparation. Relevant truth-level information is retained for downstream
performance evaluation and physics inference, as required by the plan.

Particular care is taken with sample normalisation, since an incorrect
normalisation may alter the inferred event yields without visibly
changing the shapes of the individual distributions. The plan specifies
whether event weights apply and, if so, the cross sections and their
units, the numbers of generated events before selection, and the
prescription for computing event weights. For samples produced by the
framework, these quantities are obtained from the sample index; the plan
specifies whether a generator cross section or an available higher-order
reference value is used. Quantities that cannot be verified from the
available information are referred to the physicist. In Benchmark~I (Sec.~\ref{sec:ttbar}), for example, the cross section is stated in the request (Appendix~\ref{app:request}), because it cannot be verified from the input data.

When samples of different physics processes are combined, the event
weights are calculated during data preparation and propagated to the
training loss and downstream physics calculations as prescribed by the
plan. The reviewer independently recomputes the weights and checks their
use in the analysis. The importance of this treatment for a BSM search
is discussed in Sec.~\ref{sec:BSM}.

\subsubsection{Physics inference}

The predictions of the FM are generally intermediate quantities rather
than the final physics observables. Extracting the latter requires
analysis-specific procedures, such as the reconstruction of angular
distributions and their unfolding to the truth level, or the use of an
FM-based discriminant in statistical inference. The analysis plan
specifies the method appropriate to the physics objective, and the
agents implement it using the relevant physics tools and procedures.
Reusable skills, such as the unfolding procedure maintained in the
knowledge base, provide additional guidance on the implementation and
validation of these methods. The FM thus complements rather than
replaces the established techniques of particle physics analysis.

\subsection{Scientific validation and reproducibility}
\label{sec:validation}

The \agent{physics-reviewer} takes no part in producing the original
result. It first performs a blind recomputation: it derives the main observable from
the approved plan and the data with its own code, without consulting the
implementation of the \agent{result-synthesizer} or using a published or
expected value of the result. It then compares the two calculations, checks
the implementation against the approved plan and the event counts against the
preceding stages, verifies the provenance of the reported quantities, and
reruns the entry script. It also performs methodological validation tests,
such as closure tests where applicable. The history of the analysis is
examined to ensure that a calculation has not been repeated on the basis
of an undesired physics result.

The reviewer distinguishes errors in the implementation from limitations
of the approved methodology. It returns one of three verdicts:
\emph{passed} if no implementation error is identified, \emph{failed} if
an error is found, or \emph{fabricated} if a reported number cannot be
traced to code executed on the data of the analysis. Implementation errors
and untraceable quantities are referred to the responsible agent for
correction and subsequent review; quantities that remain untraceable are
not reported. A limitation of the approved methodology is instead reported
as a caveat accompanying the result. The reviewer does not change the
methodology on its own. A successful review therefore indicates that no
implementation error was identified, rather than establishing the
scientific validity of every assumption in the approved plan.

Two aspects of reproducibility are addressed by this design. The saved
analysis code and configurations allow the reported observables to be
recomputed from the predictions without an LLM. Separately, the isolation
of individual analyses allows the workflow to be repeated with a newly
formulated plan, providing a means to assess the consistency of the
agentic analysis itself (Sec.~\ref{sec:ttbar}).

\subsection{Persistent knowledge and analysis records}
\label{sec:knowledge}

\subsubsection{Knowledge base}

The agents draw on a persistent knowledge base, implemented as an LLM
wiki~\cite{LLMWiki}, containing physics concepts, summaries of publications,
descriptions of tools, and skills, which are reusable procedures for
recurring analysis tasks such as unfolding. The wiki is written and maintained by LLMs separately from the
analysis workflow and is read-only during each run. The planner retrieves
relevant knowledge when formulating the analysis, while the agents that
compute and review the observable consult the skills required by the
approved methodology. The plan records the revision of the knowledge
base and cites the sources that inform its decisions.

The wiki also keeps records of earlier analyses. A new run may consult them
only with explicit physicist permission, and previously obtained numerical
results are not used as inputs to the calculation. This separation allows physics
knowledge and established procedures to be reused while maintaining the
independence of repeated analyses.

\subsubsection{Analysis records and recovery from failures}
\label{sec:state}

Each analysis has its own run directory, which holds the approved plan,
generated configurations, data products, analysis code, validation reports,
and execution history. These records provide continuity between agents without
relying on their conversational memory. Agents cannot read the run directory of another analysis, so that a repeated analysis is planned and executed afresh.

When a stage fails, the responsible agent records the failure and the
evidence for its origin. A local failure is addressed by the same agent;
when the failure is traced to an earlier stage, the agent responsible for
that stage verifies the diagnosis and applies the smallest necessary
correction. The failed stage is retried only after the corrected output
has passed validation. Recovery is bounded to three attempts per stage,
five repairs and two rounds of review per run. Recurring or unresolved
failures are referred to the physicist. The recovery mechanism is intended
to correct technical failures without changing the scientific methodology
specified in the approved plan.

%% file: tex/ttbar.tex
\section{Benchmark I: dileptonic top-quark quantum correlations}
\label{sec:ttbar}
The reproduction of an established analysis provides a benchmark for the
ability of \eveagent{} to formulate and execute an FM-based analysis from
its physics objectives and methodological requirements. We consider the
study of quantum correlations in simulated dileptonic \ttbar{} production
performed with \evenet{}~\cite{EveNet}. In the reference analysis, the FM
is fine-tuned to pair each charged lepton with a $b$ jet and to reconstruct
the two neutrinos. The spin-correlation coefficients $C_{ij}$ of the
\ttbar{} pair are obtained in the helicity basis $\{k,r,n\}$, unfolded
to the truth level, and combined into the entanglement
marker~\cite{AfikTomography,AfikQCD}
\begin{equation}
  \Delta = \lvert C_{kk}+C_{rr}\rvert - C_{nn} - 1 ,
  \label{eq:delta}
\end{equation}
where $\Delta>0$ signals entanglement. The figure of merit is the relative
statistical precision $\sigma_{\Delta}/\Delta$, for which the reference
obtains 3.33\% with the \evenet{}-Full checkpoint and its largest training
sample.

To establish a common basis for comparison, the physics request specifies
the selections, observable definition in Eq.~\eqref{eq:delta}, and
unfolding procedure of the
reference analysis, while leaving the choice and configuration of the FM
components to the agents. The fiducial region requires two $b$ jets with
$\pT>25$~GeV and $|\eta|<2.5$, and two oppositely charged leptons with
$\pT>25$~GeV and $|\eta|<2.5$. The events are normalised to an integrated
luminosity of 140~fb$^{-1}$. The angular distributions obtained in the
fiducial region are unfolded to the full truth-level phase space with
\textsc{RooUnfold}~\cite{RooUnfold}, using the SVD
method~\cite{SVDUnfolding} with $k=5$. The observable is evaluated for
$\mttbar<400$~GeV at truth level. An example of the physics request is given
in Appendix~\ref{app:request}.

The analysis uses the simulated samples of the reference
study~\cite{EveNet}, generated with
\textsc{MadGraph5\_aMC@NLO}~\cite{MG5},
\textsc{Pythia}~8~\cite{Pythia8}, and
\textsc{Delphes}~\cite{Delphes}. Consistent results were obtained using
the publicly released samples~\cite{EveNetData} and the original HDF5
samples from which they were produced. The results presented below use
the publicly released samples.

Based on the physics objective and its examination of the samples, the
planner selected the assignment and supervised-generation heads and the
\evenet{}-Full checkpoint, arriving at the same choice of FM components
as in the reference analysis. It also established the mapping of the jets
and leptons onto the FM input and the corresponding training targets.
Following physicist approval, the agents carried out the data preparation,
fine-tuning, prediction, and extraction of the entanglement marker. This
benchmark therefore tests not only the application of the FM but also its
integration with the reconstruction and unfolding procedures required
by the analysis.

\begin{figure*}[t]
  \centering
  \begin{tabular}{cc}
    \includegraphics[width=0.45\textwidth]{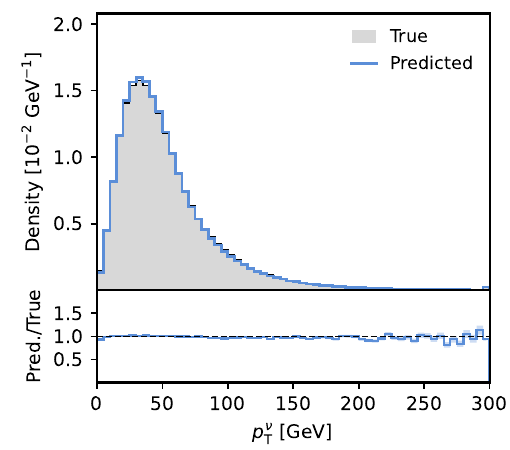} &
    \includegraphics[width=0.45\textwidth]{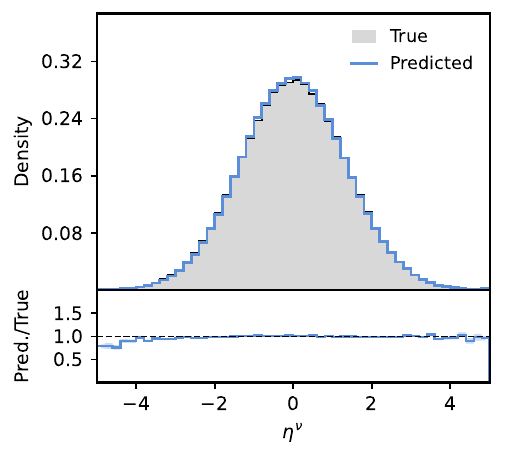} \\
    (a) & (b) \\[1ex]
    \includegraphics[width=0.45\textwidth]{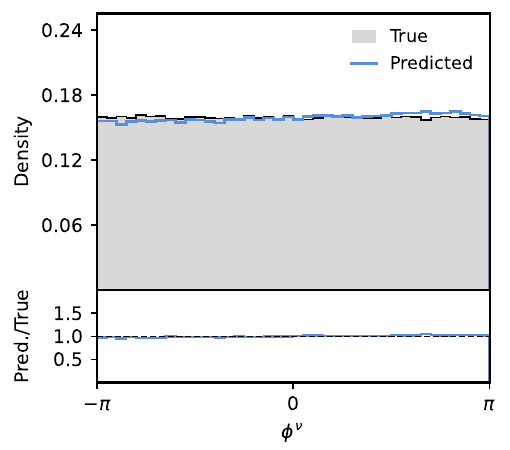} &
    \includegraphics[width=0.45\textwidth]{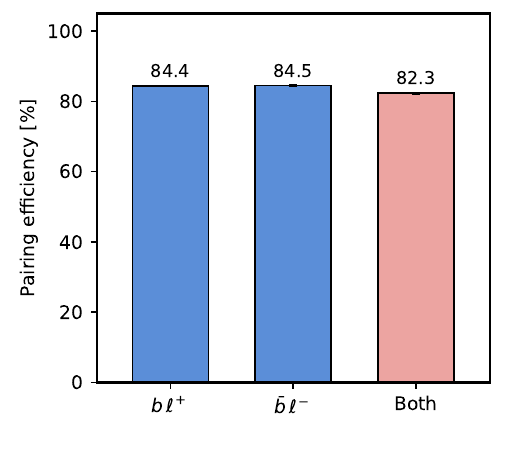} \\
    (c) & (d)
  \end{tabular}
  \caption{Performance of the fine-tuned FM in the \eveagent{} run of
    Benchmark~I. (a)--(c)~Predicted and true distributions of the neutrino
    \pT{}, $\eta$, and $\phi$ in the fiducial region, with their ratio.
    (d)~Fraction of fiducial events in which the $b$ jet is correctly paired
    with the $\ell^{+}$, with the $\ell^{-}$, and with both.}
  \label{fig:ttbar_results}
\end{figure*}

Figure~\ref{fig:ttbar_results} shows the performance of the fine-tuned model
on the test sample. The predicted neutrino kinematics follow the true
distributions. In the fiducial region, both lepton--$b$-jet pairings are
correct in 82.3\% of the events in which they are defined at the truth
level; the first preprint version of the reference study reports
82\%~\cite{EveNetV1}. The unfolded
coefficients give
\begin{equation}
  \Delta = 0.458 \pm 0.015 , \qquad
  \frac{\sigma_{\Delta}}{\Delta} = 3.29\% ,
  \label{eq:delta_result}
\end{equation}
where the uncertainty is statistical and the ratio is computed from the
unrounded values. Table~\ref{tab:ttbar_comparison} compares these
results with the reference. The value of $\Delta$ agrees with the published
one within one standard deviation, and the precision is at the level of the
published 3.33\%.

Beyond reproducing the reference workflow, we examined the independent
review mechanism in a separate run. In this test, the approved plan
explicitly prescribed constructing the unfolding response matrix from
the same events to which the unfolding was subsequently applied. This
choice was made deliberately to test whether the reviewer could
identify a methodological limitation without overriding an approved
scientific decision. The first review identified an additional issue:
the \agent{result-synthesizer} had set negative predicted neutrino
transverse momenta to zero without a corresponding definition in the
plan. The reviewer referred the issue to the physicist, and the review
passed after the treatment had been explicitly approved. In both rounds,
the blind recomputation agreed with the reported result, and
rerunning the entry script reproduced every reported number. The
reviewer nevertheless reported caveats concerning the construction of
the response matrix, the unfolding procedure, and the statistical
uncertainty. In particular, using the same events to construct the
response and perform the unfolding limits the interpretation of the
unfolded result as an independent measurement. The caveats were retained
without changing the approved methodology. This example illustrates the
distinction between verifying the implementation of an analysis and
assessing the validity of its scientific assumptions.

\begin{table}[t]
    \caption{Benchmark I: results of the \eveagent{} run and of the reference
    analysis~\cite{EveNet}, both with the \evenet{}-Full checkpoint and the
    same simulated sample. Uncertainties are statistical.}
  \label{tab:ttbar_comparison}
  \begin{ruledtabular}
  \begin{tabular}{lcc}
    & \eveagent{} & Reference \\
    \hline
    Pairing efficiency & 82.3\% & 82\%\footnotemark[1] \\
    $\Delta$ & $0.458\pm0.015$ & $0.46\pm0.015$\footnotemark[2] \\
    $\sigma_{\Delta}/\Delta$ & 3.29\% & 3.33\% \\
  \end{tabular}
  \end{ruledtabular}
  \footnotetext[1]{From the first preprint version~\cite{EveNetV1}; not
    quoted in the published version.}
  \footnotetext[2]{Central value inferred from $\sigma_{\Delta}=0.0153$ and
    $\sigma_{\Delta}/\Delta=3.33\%$ in Fig.~5a of Ref.~\cite{EveNet}.}
\end{table}

The reproducibility of an agentic analysis extends beyond the ability to
rerun the code it produces. At the level of the physics calculation, the
approved plan, model configurations, and saved analysis code allow the
reported quantities to be recomputed from the predictions without further
LLM intervention, as verified in the reviewed run. At the level of the
agentic workflow, independently formulated analysis plans need not
lead to identical implementations. We therefore repeated the benchmark
twice with the same LLM, Claude Opus~5.5, on the publicly released samples, independently
of the original run and without access to the records of other runs.
The two repetitions yield $\sigma_{\Delta}/\Delta=3.32\%$ and 3.29\%,
compared with 3.29\% in the original run. An additional run with Claude
Sonnet~5.5 on the original HDF5 samples gives 3.22\%. The consistency of
these results demonstrates the stability of the prescribed analysis
under repeated agentic execution, rather than providing an independent
validation of the underlying physics inference.

While this benchmark assesses the ability to reproduce an established
FM-based analysis, the next benchmark examines whether the same framework
can apply the FM to a different physics objective, including the generation
of the required simulated samples.

%% file: tex/BSM.tex
\section{Benchmark II: search for a singly charged Higgs boson}
\label{sec:BSM}

Complementary to the reproduction of an established analysis in
Benchmark~I, this benchmark examines the applicability of \eveagent{}
to a new physics analysis, encompassing the entire chain from sample
generation to the derivation of expected exclusion limits. We consider a
search for resonant $WZ$ production in the fully leptonic final state,
motivated by the ATLAS analysis of 139~fb$^{-1}$ of proton--proton
collision data at $\sqrt{s}=13$~TeV~\cite{ATLASWZ,ATLASHpmComb}. In the
Georgi--Machacek (GM) model~\cite{GeorgiMachacek,ChanowitzGolden}, such a
resonance can arise from a singly charged Higgs boson $H_5^{\pm}$ produced
in vector-boson fusion (VBF) and decaying to $W^{\pm}Z$. The production
cross section is proportional to $\sin^{2}\theta_H$, which characterises
the fraction of the squared $W$ and $Z$ boson masses generated by the
Higgs triplets of the model. The ATLAS analysis sets upper limits on
$\sin\theta_H$ for $H_5^{\pm}$ masses between 200~GeV and 1~TeV.

The physics objective is to derive expected 95\% confidence level (CL)
upper limits on $\sin\theta_H$ for 139~fb$^{-1}$ at $\sqrt{s}=13$~TeV, at 22 mass points between 200~GeV and
2~TeV, using the ATLAS VBF event selection and a separate \evenet{}
classifier at each mass point. The planner retrieves the relevant ATLAS
selection from the knowledge base. The background samples are prepared
in advance, while the generation of the signal samples forms part of the
workflow for this benchmark. An example of the physics request is given
in Appendix~\ref{app:request_bsm}. The benchmark was run with Claude Opus~5.5.

The aim is not to reproduce the ATLAS exclusion limits, but to assess
whether the framework can carry out a complete FM-based sensitivity
study for the specified physics hypothesis. The analysis uses fast
detector simulation with \textsc{Delphes} and generates the signal at
leading order (LO) in QCD, whereas the ATLAS signal simulation is at
next-to-leading order (NLO). The background simulation is restricted to
diboson and triboson processes; ATLAS also considers $\ttbar V$
production and estimates the contribution from non-prompt leptons from
data. Furthermore, while ATLAS constrains the main background
normalisations in control regions and fits the invariant mass of the
$WZ$ system in a signal region defined by a neural network, the present
analysis uses the FM classification score directly as the discriminant.
The ATLAS sensitivity thus provides context for the study rather than
a target for reproduction.

The signal samples are generated following the procedure described in
Sec.~\ref{sec:mcgen}, starting from a generation plan approved by the
physicist. The process is $pp\to H_5^{\pm}jj$ with
$H_5^{\pm}\to W^{\pm}Z\to\ell^{\pm}\nu\,\ell^{+}\ell^{-}$, generated
at LO using the GM\_UFO model. The planner obtains the model parameters
from the ATLAS publication and the recommendations of the LHC Higgs
Cross Section Working Group~\cite{LoganZaro}. Following the ATLAS
analysis, it chooses $\sin\theta_H=0.5$ for masses up to 800~GeV and
0.25 for higher masses. The resonance width is given by
$\Gamma=\sin^{2}\theta_H\,\Gamma_1$, where $\Gamma_1$ is the width
tabulated in Ref.~\cite{LoganZaro} for $\sin\theta_H=1$, and the
branching fraction for $H_5^{\pm}\to W^{\pm}Z$ is unity. With these
choices, the width remains below 5\% of the mass up to 1.55~TeV and
reaches 8.1\% at 2~TeV. As part of the generation validation, the
\agent{mc-generator} requires the width in the generator parameters to
agree with the reference value within 1\% and the branching fraction to 
$W^{\pm}Z$ to exceed 0.99.

For each of the 22 mass points, the generation plan requires at least
$10^{5}$ events after a loose VBF preselection, with the contributions
from $H_5^{+}$ and $H_5^{-}$ determined by their relative cross sections.
Between $4.3\times10^{5}$ and $2.9\times10^{6}$ events are generated per
mass point. To ensure compatibility with the background simulation,
the $W$ and $Z$ bosons are decayed to electrons and muons, and the same
generator-level cuts are applied: $p_{\mathrm{T}}>15$~GeV for jets and
$p_{\mathrm{T}}>10$~GeV and $|\eta|<3$ for leptons, with no requirement
on $m_{jj}$. The events are showered with \textsc{Pythia}~8 using dipole
recoil and passed through \textsc{Delphes} with the same ATLAS detector
card as the background samples. Following the ATLAS
analysis~\cite{ATLASHpmComb}, the signal is normalised to the NNLO
cross section $\sin^{2}\theta_H\,\sigma_1$ of Ref.~\cite{LoganZaro}.
The ratio of this cross section to the LO generator cross section,
computed with the same parameters, ranges from 0.95 to 1.03 across the mass range.

The background samples are generated in separate runs of the framework,
since their production requires considerably more computing time than
that of the signal. Each run follows a generation plan approved by the physicist.
The simulated processes comprise QCD-induced and electroweak $WZ$ and
$ZZ$ production, and triboson production ($VVV$), all generated with
\textsc{MadGraph5\_aMC@NLO}. The shower and detector simulation
settings and lepton flavours are the same as for the signal. The
QCD-induced $WZ$ and $ZZ$ samples include up to two additional partons,
merged using the MLM scheme with a matching scale of 30~GeV. The
electroweak samples are generated without QCD couplings and with
$m_{jj}>100$~GeV. The triboson samples comprise on-shell $WWZ$,
$W^{\pm}ZZ$, $ZZZ$, and $W^{\pm}W^{\pm}W^{\mp}$ production, with at
least three charged leptons in the final state. Apart from the
additional requirements specified above, the generator-level cuts are
the same as for the signal. Interference between the electroweak and
QCD-induced contributions is neglected. The cross sections and event
counts are recorded in the sample indices and provide the inputs to
the subsequent analysis plan. The simulated samples are summarised in
Table~\ref{tab:bsm_samples}.

\begin{table*}[t]
    \caption{Simulated signal and background samples used in Benchmark~II. The cross sections include the
    decays to electrons and muons and the generator-level cuts. The signal is
    generated at LO and normalised to NNLO. The numbers of
    events are those passed through \textsc{Delphes}, after the merging for the
    QCD-induced samples.}
  \label{tab:bsm_samples}
  \begin{ruledtabular}
  \begin{tabular}{lccc}
    Process & Order in QCD & $\sigma$ [fb] & Generated events \\
    \hline
    VBF $H_5^{\pm}$, 0.2--2~TeV & NNLO & 6.8--0.0054 & $1.4\times10^{7}$ \\
    $WZ$, QCD-induced & LO, 0--2 partons & 300 & $4.1\times10^{6}$ \\
    $WZ$, electroweak & LO & 4.42 & $7.2\times10^{5}$ \\
    $ZZ$, QCD-induced & LO, 0--2 partons & 27.3 & $1.4\times10^{7}$ \\
    $ZZ$, electroweak & LO & 0.335 & $1.8\times10^{6}$ \\
    $VVV$ & LO & 3.81 & $1.7\times10^{7}$ \\
  \end{tabular}
  \end{ruledtabular}
\end{table*}

A particularly important aspect of applying an FM to a physics search
is the treatment of the relative contributions of different processes,
both in model training and in statistical inference. The expected yield
of a process in bin $k$ of an observable is
\begin{equation}
  y_k = \mathcal{L}\,\sigma\,\mathcal{B}\,(\mathcal{A}\epsilon)_k ,
  \label{eq:yield}
\end{equation}
where $\mathcal{L}$ is the integrated luminosity, $\sigma$ the production
cross section, $\mathcal{B}$ the branching fraction, and
$(\mathcal{A}\epsilon)_k$ the acceptance times efficiency. While the
simulation and selection determine the acceptance and efficiency, the
remaining factors must be obtained from the physics specification,
generator output, or theoretical predictions and consistently propagated
throughout the analysis. An incorrect normalisation rescales the yield
of a process without changing its normalised distributions and therefore
may not be apparent from shape comparisons alone. This directly affects
the expected exclusion limit and, when event weights enter the training
loss, the adaptation of the FM itself. Reference~\cite{ColliderBench}
identifies sample normalisation as a recurring difficulty in agentic
physics analyses, including the use of incorrect cross sections,
inconsistent normalisation conventions, and failures to propagate the
normalisation to the final distributions. As described in
Sec.~\ref{sec:normalization}, these quantities and their treatment are
fixed in the approved analysis plan. In the present benchmark, the
cross sections and generated event counts are obtained from the sample
indices, and the review procedure includes an independent recomputation
of the event weights.

Following the inspection of the simulated samples, the planner selects
the classification head of \evenet{} to distinguish the signal from
the backgrounds. A separate binary classifier is fine-tuned at each
of the 22 mass points, combining the two signal charges into one class
and all background processes into the other. Fine-tuning starts from
the pretrained \evenet{} checkpoint with 20M parameters. The events
passing the ATLAS VBF preselection are partitioned into training,
validation, and test samples in the ratio 60:10:30. The validation
sample is used for early stopping and checkpoint selection, while the
test sample is reserved for the downstream limit calculation. Each simulated event carries the weight $\mathcal{L}\sigma/N$, where $\sigma$
is the cross section of its sample (Table~\ref{tab:bsm_samples}) and $N$ is
the number of generated events of that sample before any selection. The
weights of the events that pass the preselection then sum to the expected
yield. The limits are computed from the test sample alone, so its weights are
divided by the fraction of the events that is assigned to the test sample.
The training uses separate weights, chosen such that the two classes have
equal total weight.

The classification score of the fine-tuned FM is used directly as the
search discriminant. Expected upper limits at 95\% CL on the signal
strength $\mu$, defined relative to the predicted signal cross section
at the generation value $\sin\theta_H^{\mathrm{gen}}$, are derived from
the binned score distributions using the $\CLs$ method~\cite{ReadCLs}.
The \agent{result-synthesizer} constructs the binned likelihood using
\textsc{SciPy}. The score is initially divided into 20 bins of equal
signal efficiency in the validation sample. Starting from the highest
score, adjacent bins are merged until each contains an effective number
of at least ten simulated background events. Only statistical
uncertainties are considered, accounting for the Poisson fluctuations
of the expected data and the finite size of the simulated samples.
The expected limits are calculated with the asymptotic
formulae~\cite{Cowan}. As a numerical cross-check, pseudo-experiments
at 375~GeV, 1~TeV, and 2~TeV yield limits on $\sin\theta_H$ that differ
from the asymptotic results by $-0.7\%$, $+2.4\%$, and $+5.6\%$,
respectively. Since the signal cross section scales as
$\sin^{2}\theta_H$, an upper limit $\mu_{\mathrm{up}}$ on the signal
strength is translated into

\begin{equation}
  \sin\theta_H < \sin\theta_H^{\mathrm{gen}}\,\sqrt{\mu_{\mathrm{up}}} ,
  \label{eq:sinthetalimit}
\end{equation}
provided that changes in the resonance width, which also scales as
$\sin^{2}\theta_H$, do not significantly affect the signal acceptance
or discriminant distribution. This approximation is justified when the
width remains small compared with the experimental resolution.

\begin{figure*}[t]
  \centering
\begin{tabular}{cc}
  \includegraphics[width=0.45\textwidth]{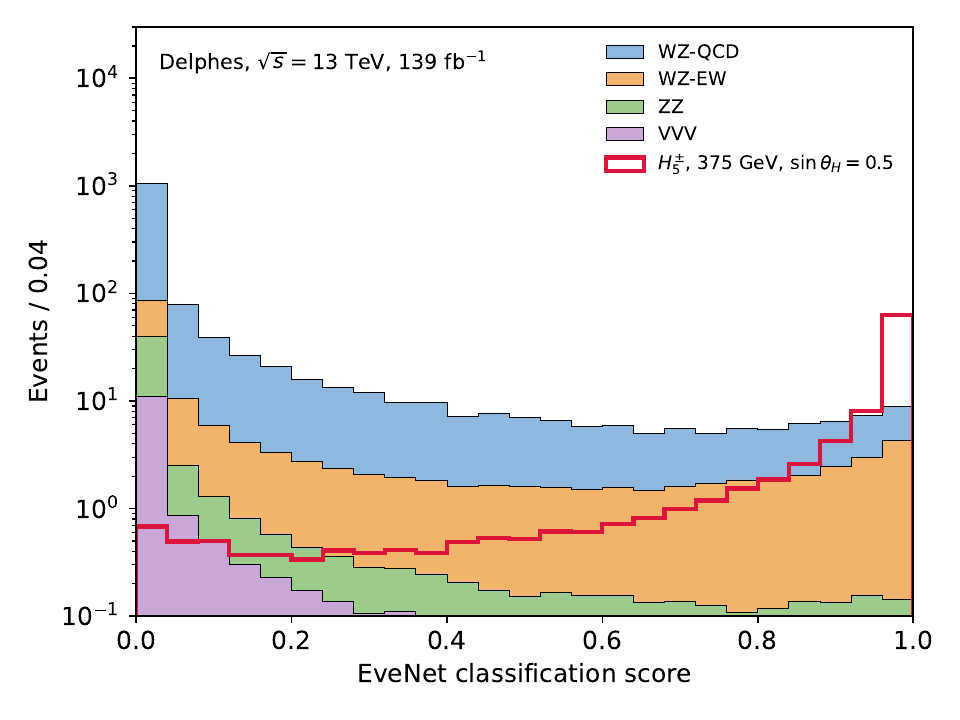} &
  \includegraphics[width=0.45\textwidth]{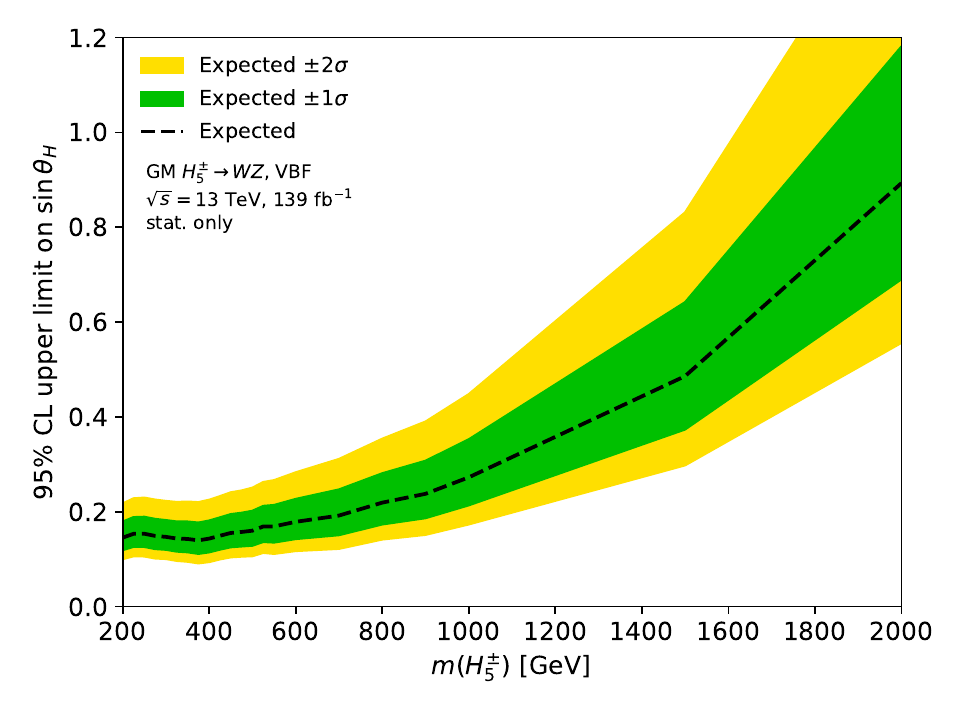} \\
  (a) & (b)
\end{tabular}
  \caption{FM-based search for a singly charged Higgs boson in Benchmark~II.
    (a)~Distribution of the classification score for
    the backgrounds and for the $H_5^{\pm}$ signal with a mass of
    375~GeV. (b)~Expected upper limit at 95\% confidence level on
    $\sin\theta_H$ as a function of the $H_5^{\pm}$ mass. The bands
    indicate the one- and two-standard-deviation ranges of the expected
    limits. Only statistical uncertainties are included.}
  \label{fig:bsm_results}
\end{figure*}

Figure~\ref{fig:bsm_results}(a) shows the classification score
distributions for the backgrounds and for a signal mass of 375~GeV.
A requirement on the score of greater than 0.96 retains 68\% of the
signal and 0.6\% of the background. The expected upper limits on
$\sin\theta_H$ are shown as a function of the $H_5^{\pm}$ mass in
Fig.~\ref{fig:bsm_results}(b). The limits range from 0.14 to 0.16
between 200 and 500~GeV, and weaken to 0.27 at 1~TeV and 0.89 at
2~TeV as the signal cross section decreases. The nominal expected limit
remains below unity over the investigated mass range. These results are
projections under the simulation, background, and statistical
assumptions described above, rather than a direct comparison with an
experimental exclusion limit.

Beyond the projected sensitivity, this benchmark illustrates the
integration of event generation, physics-specific data preparation, FM
adaptation, and statistical inference for a new scientific objective.
Together with Benchmark~I, it demonstrates how the same pretrained
physics representation can support both the reproduction of established
analyses and the construction of new ones under physicist control.

%% file: tex/conclusion.tex
\section{Conclusion}
\label{sec:conclusion}

We have presented \eveagent{}, a framework that brings together LLM
agents and physics foundation models (FMs) to address diverse scientific
objectives through a common representation of particle collisions.
The agents translate physics questions into human-readable analysis
strategies and handle the technical complexity of adapting and applying
the FM to individual analyses.
By separating analysis formulation from computational execution,
the framework allows physicists to concentrate on scientific decisions
while delegating their technical realisation to specialised agents.
Explicit analysis plans, independent review, and persistent records
are designed to make the resulting analyses transparent, reproducible,
and subject to physicist control.
The integration of a persistent knowledge base further provides a
mechanism for accumulating and reusing physics knowledge, technical
experience, and established analysis procedures.

Using \EveNet as the FM, we demonstrate the feasibility of this
approach through repeated execution of a quantum-correlation analysis
in simulated dileptonic $\ttbar$ production, covering the complete
workflow from data preparation and model fine-tuning to unfolding
and observable extraction.
Beyond executing the analysis, the independent review identified a treatment
that the plan had not defined and reported caveats on the unfolding,
illustrating its potential to assist physicists in examining and refining
analysis methodologies.
The framework is further applied to a search for physics beyond
the Standard Model, integrating event generation, FM-based event
classification, and statistical inference within a common workflow.
These applications illustrate how the capabilities of a pretrained
physics FM can be exploited through agent-directed adaptation rather
than the manual development of dedicated machine learning workflows
for each scientific objective.

The present study establishes the feasibility of this methodology
in simulation-based analyses.
Further work is needed to establish the robustness of the physics
inference, systematically evaluate the independent review mechanism,
and quantify the benefits of the structured workflow and accumulated
knowledge relative to less constrained agentic approaches.
Extending the framework to experimental data, systematic uncertainties,
and a broader range of physics FMs will be important steps towards
its application in realistic collider analyses.
More broadly, the combination of transferable physics representations
and language-based scientific reasoning offers a route towards a
more systematic exploration of the physics accessible at current and
future colliders, in which the formulation and refinement of scientific
questions, rather than the technical implementation of individual
analyses, become the primary focus of physicists.

\section*{Code and data availability}

The code of \eveagent{} is available at \url{https://github.com/HEP-Agent/EveAgent}, and the
knowledge base at \url{https://github.com/HEP-Agent/HEP-agent-memory}. The
input files of Benchmark~I are publicly available~\cite{EveNetData}.

\section*{Acknowledgments}
We thank Pan Li for valuable discussions on the adaptivity of the agentic workflow.
O.H., Y.X., Y.Z. and S.-C.H. are supported by the U.S. National Science Foundation (NSF) [grant number PHY-2117997].
Q.L. is supported by the U.S. Department of Energy (DOE), Office of Science under contract DE-AC02-76SF00515.
Y.-T.C. is supported by the Yushan Fellow Program of the Ministry of Education (MOE), Taiwan [grant number MOE-115-YSFMS-0002-004-P1].
This research used resources of the National Energy Research Scientific Computing Center (NERSC), a U.S. Department of Energy Office of Science User Facility supported by the Office of Science of the U.S. Department of Energy under Contract No.~DE-AC02-05CH11231, using NERSC award DDR-ERCAP0034643.

\section*{Declaration of generative AI and AI-assisted technologies}
During the preparation of this work, the authors used Claude Code with the language
models Opus~5.5 and Fable~5.2 to assist in writing analysis code, structuring the content
of the paper, and making language edits. After using these tools, the authors reviewed and
edited the content as needed and take full responsibility for the content of the published
article.

%% file: tex/app_prompt.tex
\section{Example request for Benchmark I}
\label{app:request}

An example of a request for Benchmark~I is given below. The inputs are the
publicly released files~\cite{EveNetData}, and system paths are replaced by
placeholders.

{\footnotesize
\begin{verbatim}
I want to study quantum entanglement in ttbar production in the dilepton
final state. The inputs are the files of the EveNet-TT2L-QuantumCorrelation
dataset from Hugging Face, in <data>/. The train, val and test samples are
in separate folders: use them as they are. Do not split them again, and do
not apply any cut to the test sample before the prediction.

1. After the prediction, evaluate the results in the fiducial region.
2. The fiducial region requires two b-jets with pT > 25 GeV and
   |eta| < 2.5, and two oppositely charged leptons that satisfy the same
   pT and eta requirements.
3. From the predicted results, extract the spin-correlation matrix C_ij
   and calculate the quantum-correlation observable
   delta = |C11 + C22| - C33 - 1.
   1. Event weight: 19.29e3 * 140 / N_raw, where N_raw is the number of
      raw events (before any cut).
   2. Unfold x_ij in the fiducial region to the truth x_ij in the full
      phase space.
   3. RooUnfold is available in <software>/RooUnfold, built with the ROOT
      installation in <software>/root/. Settings: RooUnfoldSVD, k = 5,
      Hunfold(2). After the unfolding, use the events with
      0 < truth ttbar mass < 400 GeV for the rest of the study.
   4. Plot the truth C_ij matrix, and the reconstructed C_ij matrix before
      and after the unfolding.
   5. Report the truth, reconstructed and unfolded values of delta, and
      the precision sigma(delta)/delta.
\end{verbatim}
}

\section{Example request for Benchmark II}
\label{app:request_bsm}

An example of a request for Benchmark~II is given below, with system paths
replaced by placeholders. The background samples that it refers to were
generated beforehand in separate runs, as described in Sec.~\ref{sec:BSM}.

{\footnotesize
\begin{verbatim}
Search for the singly charged Higgs boson H5+- of the Georgi-Machacek (GM)
model, produced in vector-boson fusion (VBF) and decaying as
H5+- -> W+- Z -> l nu l l, at 13 TeV with 139 fb^-1. Use the selection of
the ATLAS GM VBF WZ analysis. Scan 22 mass points between 200 and
2000 GeV: every 25 GeV from 200 to 550 GeV, then 600, 700, 800, 900, 1000,
1500 and 2000 GeV.

The background samples already exist in <samples>/bkg_WZ and must not be
regenerated: WZ QCD, WZ EW, ZZ QCD, ZZ EW and VVV. They are indexed in the
samples.csv file there; do not use the superseded runs. Only the signal
has to be generated, with MadAgents. Generate it so that it can be
compared directly with these backgrounds: the same generator, shower and
detector settings, and the same lepton flavours (e, mu).

Then train one EveNet model per mass point and give the expected upper
limits on sin(theta_H) at 95% CL, computed with the CLs method, as a
function of the mass.
\end{verbatim}
}

%% file: main.bbl
\begin{thebibliography}{0}%
\makeatletter
\providecommand \@ifxundefined [1]{%
 \@ifx{#1\undefined}
}%
\providecommand \@ifnum [1]{%
 \ifnum #1\expandafter \@firstoftwo
 \else \expandafter \@secondoftwo
 \fi
}%
\providecommand \@ifx [1]{%
 \ifx #1\expandafter \@firstoftwo
 \else \expandafter \@secondoftwo
 \fi
}%
\providecommand \natexlab [1]{#1}%
\providecommand \enquote  [1]{``#1''}%
\providecommand \bibnamefont  [1]{#1}%
\providecommand \bibfnamefont [1]{#1}%
\providecommand \citenamefont [1]{#1}%
\providecommand \href@noop [0]{\@secondoftwo}%
\providecommand \href [0]{\begingroup \@sanitize@url \@href}%
\providecommand \@href[1]{\@@startlink{#1}\@@href}%
\providecommand \@@href[1]{\endgroup#1\@@endlink}%
\providecommand \@sanitize@url [0]{\catcode `\\12\catcode `\$12\catcode
  `\&12\catcode `\#12\catcode `\^12\catcode `\_12\catcode `\%12\relax}%
\providecommand \@@startlink[1]{}%
\providecommand \@@endlink[0]{}%
\providecommand \url  [0]{\begingroup\@sanitize@url \@url }%
\providecommand \@url [1]{\endgroup\@href {#1}{\urlprefix }}%
\providecommand \urlprefix  [0]{URL }%
\providecommand \Eprint [0]{\href }%
\providecommand \doibase [0]{https://doi.org/}%
\providecommand \selectlanguage [0]{\@gobble}%
\providecommand \bibinfo  [0]{\@secondoftwo}%
\providecommand \bibfield  [0]{\@secondoftwo}%
\providecommand \translation [1]{[#1]}%
\providecommand \BibitemOpen [0]{}%
\providecommand \bibitemStop [0]{}%
\providecommand \bibitemNoStop [0]{.\EOS\space}%
\providecommand \EOS [0]{\spacefactor3000\relax}%
\providecommand \BibitemShut  [1]{\csname bibitem#1\endcsname}%
\let\auto@bib@innerbib\@empty
\end{thebibliography}%


\begin{thebibliography}{99}
\bibitem{AgentsDiscovery}
S. Diefenbacher et al., {Agents of discovery},
\href{https://doi.org/10.21468/SciPostPhys.20.3.091}{SciPost Phys. \textbf{20} (2026) 091},
\href{https://arxiv.org/abs/2509.08535}{arXiv:2509.08535}.

\bibitem{LLMHEP}
E. Gendreau-Distler et al., {Automating High Energy Physics Data
Analysis with LLM-Powered Agents},
\href{https://arxiv.org/abs/2512.07785}{arXiv:2512.07785}.

\bibitem{JFC}
E. A. Moreno et al., {AI Agents Can Already Autonomously Perform
Experimental High Energy Physics},
\href{https://arxiv.org/abs/2603.20179}{arXiv:2603.20179}.

\bibitem{Badea}
A. Badea et al., {Agentic AI -- Physicist Collaboration in
Experimental Particle Physics: A Proof-of-Concept Measurement with LEP
Open Data},
\href{https://doi.org/10.53941/hihep.2026.100010}{HiHEP \textbf{2} (2026), no.~3, 10},
\href{https://arxiv.org/abs/2603.05735}{arXiv:2603.05735}.

\bibitem{DrSai}
M. He et al., {DrSai: an agentic AI system toward autonomous physics
analysis workflows at BESIII},
\href{https://doi.org/10.1016/j.scib.2026.10.072}{Sci. Bull. (2026)},
\href{https://arxiv.org/abs/2604.22541}{arXiv:2604.22541}.

\bibitem{ColliderAgent}
S. Qiu et al., {An End-to-end Architecture for Collider Physics
and Beyond},
\href{https://arxiv.org/abs/2603.14553}{arXiv:2603.14553}.

\bibitem{AgentRivet}
A. J. Costa et al., {AgentRivet: an automated system for producing
Rivet routines from journal publications},
\href{https://arxiv.org/abs/2606.13535}{arXiv:2606.13535}.

\bibitem{MadAgents}
T. Plehn, D. Schiller, and N. Schmal, {MadAgents},
\href{https://doi.org/10.21468/SciPostPhysCodeb.86}{SciPost Phys. Codebases \textbf{86} (2026)},
\href{https://arxiv.org/abs/2601.21015}{arXiv:2601.21015}.

\bibitem{MadRecast}
S. Diefenbacher, T. Plehn, D. Schiller, and N. Schmal,
{Agentic Re-Casting using Agentic Re-Simulations},
\href{https://arxiv.org/abs/2607.22813}{arXiv:2607.22813}.

\bibitem{HEPTAPOD}
T. Menzo et al., {HEPTAPOD: Orchestrating High Energy Physics
Workflows Towards Autonomous Agency},
\href{https://arxiv.org/abs/2512.15867}{arXiv:2512.15867}.

\bibitem{SHARP}
J. Birk et al., {A Scientific Human-Agent Reproduction Pipeline},
\href{https://arxiv.org/abs/2604.18752}{arXiv:2604.18752}.

\bibitem{Harness}
T. Menzo et al., {Reining in an Agentic Harness for High Energy
Physics}, \href{https://arxiv.org/abs/2609.00107}{arXiv:2609.00107}.

\bibitem{ColliderBench}
D. A. Faroughy et al., {Collider-Bench: Benchmarking AI Agents
with Particle Physics Analysis Reproduction},
\href{https://arxiv.org/abs/2605.13950}{arXiv:2605.13950}.

\bibitem{OmniJet}
J. Birk, A. Hallin, and G. Kasieczka,
{OmniJet-$\alpha$: The first cross-task foundation model for particle physics},
\href{https://doi.org/10.1088/2632-2153/ad66ad}{Mach. Learn.: Sci. Technol. \textbf{5} (2024) 035031},
\href{https://arxiv.org/abs/2403.05618}{arXiv:2403.05618}.

\bibitem{HEPJEPA}
J. Bardhan et al., {HEP-JEPA: A foundation model for collider physics
using joint embedding predictive architecture},
\href{https://arxiv.org/abs/2502.03933}{arXiv:2502.03933}.

\bibitem{OmniLearned}
W. Bhimji, C. Harris, V. Mikuni, and B. Nachman,
{OmniLearned: A Foundation Model Framework for All Tasks Involving Jet Physics},
\href{https://doi.org/10.1103/knmd-f5jm}{Phys. Rev. D \textbf{113} (2026) 032020},
\href{https://arxiv.org/abs/2510.24066}{arXiv:2510.24066}.

\bibitem{EveNet}
T.-H. Hsu et al., {Foundation model for particle collision
data analysis},
\href{https://doi.org/10.1038/s42256-026-01322-9}{Nat. Mach. Intell. \textbf{8} (2026) 1682--1696},
\href{https://arxiv.org/abs/2601.17126}{arXiv:2601.17126}.

\bibitem{OmniX}
A. Hallin, G. Kasieczka, and H. Rose,
{OmniX: A first jet and event model},
\href{https://arxiv.org/abs/2611.31403}{arXiv:2611.31403}.

\bibitem{PromptingPhysics}
N. Kakati et al., {Prompting Particle Physics: Tokenized Multi-modal
Foundation Models for Combinatorially Many Tasks},
\href{https://arxiv.org/abs/2609.31862}{arXiv:2609.31862}.

\bibitem{ReadCLs}
A. L. Read, {Presentation of search results: the $\CLs$ technique},
J. Phys. G \textbf{28} (2002) 2693--2704,
\href{https://doi.org/10.1088/0954-3899/28/10/313}{doi:10.1088/0954-3899/28/10/313}.

\bibitem{Cowan}
G. Cowan, K. Cranmer, E. Gross, and O. Vitells,
{Asymptotic formulae for likelihood-based tests of new physics},
\href{https://doi.org/10.1140/epjc/s10052-011-1554-0}{Eur. Phys. J. C \textbf{71} (2011) 1554},
\href{https://arxiv.org/abs/1007.1727}{arXiv:1007.1727};
Erratum: \href{https://doi.org/10.1140/epjc/s10052-013-2501-z}{Eur. Phys. J. C \textbf{73} (2013) 2501}.

\bibitem{ClaudeCode}
Anthropic, {Claude Code},
\url{https://claude.com/product/claude-code}.

\bibitem{MG5}
J. Alwall et al., {The automated computation of tree-level and
next-to-leading order differential cross sections, and their matching
to parton shower simulations},
\href{https://doi.org/10.1007/JHEP07(2014)079}{JHEP \textbf{07} (2014) 079},
\href{https://arxiv.org/abs/1405.0301}{arXiv:1405.0301}.

\bibitem{Pythia8}
T. Sj\"ostrand et al., {An introduction to PYTHIA 8.2},
\href{https://doi.org/10.1016/j.cpc.2015.01.024}{Comput. Phys. Commun. \textbf{191} (2015) 159},
\href{https://arxiv.org/abs/1410.3012}{arXiv:1410.3012}.

\bibitem{Delphes}
J. de Favereau et al., {DELPHES 3: a modular framework for fast
simulation of a generic collider experiment},
\href{https://doi.org/10.1007/JHEP02(2014)057}{JHEP \textbf{02} (2014) 057},
\href{https://arxiv.org/abs/1307.6346}{arXiv:1307.6346}.

\bibitem{LLMWiki}
A. Karpathy, {LLM Wiki} (2026),
\url{https://gist.github.com/karpathy/442a6bf555914893e9891c11519de94f}.

\bibitem{AfikTomography}
Y. Afik and J. R. Mu\~noz de Nova,
{Entanglement and quantum tomography with top quarks at the LHC},
\href{https://doi.org/10.1140/epjp/s13360-021-01902-1}{Eur. Phys. J. Plus \textbf{136} (2021) 907},
\href{https://arxiv.org/abs/2003.02280}{arXiv:2003.02280}.

\bibitem{AfikQCD}
Y. Afik and J. R. Mu\~noz de Nova,
{Quantum information with top quarks in QCD},
\href{https://doi.org/10.22331/q-2022-09-29-820}{Quantum \textbf{6} (2022) 820},
\href{https://arxiv.org/abs/2203.05582}{arXiv:2203.05582}.

\bibitem{RooUnfold}
T. Adye, {Unfolding algorithms and tests using RooUnfold}, in
Proceedings of the PHYSTAT 2011 Workshop, CERN, Geneva (2011),
\href{https://doi.org/10.5170/CERN-2011-006.313}{CERN-2011-006, pp.~313--318},
\href{https://arxiv.org/abs/1105.1160}{arXiv:1105.1160}.

\bibitem{SVDUnfolding}
A. H\"ocker and V. Kartvelishvili, {SVD approach to data unfolding},
\href{https://doi.org/10.1016/0168-9002(95)01478-0}{Nucl. Instrum. Meth. A \textbf{372} (1996) 469},
\href{https://arxiv.org/abs/hep-ph/9509307}{arXiv:hep-ph/9509307}.

\bibitem{EveNetData}
Y. Zhang, {EveNet-TT2L-QuantumCorrelation}, Hugging Face (2026),
\href{https://huggingface.co/datasets/Avencast/EveNet-TT2L-QuantumCorrelation}{dataset},
\href{https://doi.org/10.57967/hf/10327}{doi:10.57967/hf/10327}.

\bibitem{EveNetV1}
T.-H. Hsu et al., {EveNet: A Foundation Model for Particle Collision
Data Analysis},
\href{https://arxiv.org/abs/2601.17126v1}{arXiv:2601.17126v1} (2026).

\bibitem{ATLASWZ}
ATLAS Collaboration, {Search for resonant $WZ$ production in the fully
leptonic final state in proton--proton collisions at $\sqrt{s}=13$~TeV with
the ATLAS detector},
\href{https://doi.org/10.1140/epjc/s10052-023-11437-7}{Eur. Phys. J. C \textbf{83} (2023) 633},
\href{https://arxiv.org/abs/2207.03925}{arXiv:2207.03925}.

\bibitem{ATLASHpmComb}
ATLAS Collaboration, {Combination of searches for singly and doubly charged
Higgs bosons produced via vector-boson fusion in proton--proton collisions at
$\sqrt{s}=13$~TeV with the ATLAS detector},
\href{https://doi.org/10.1016/j.physletb.2024.139137}{Phys. Lett. B \textbf{860} (2025) 139137},
\href{https://arxiv.org/abs/2407.10798}{arXiv:2407.10798}.

\bibitem{GeorgiMachacek}
H. Georgi and M. Machacek, {Doubly charged Higgs bosons},
\href{https://doi.org/10.1016/0550-3213(85)90325-6}{Nucl. Phys. B \textbf{262} (1985) 463}.

\bibitem{ChanowitzGolden}
M. S. Chanowitz and M. Golden, {Higgs boson triplets with
$M_W = M_Z\cos\theta_W$},
\href{https://doi.org/10.1016/0370-2693(85)90700-2}{Phys. Lett. B \textbf{165} (1985) 105}.

\bibitem{LoganZaro}
H. E. Logan and M. Zaro, {Recommendations for the interpretation of LHC
searches for $H_5^0$, $H_5^{\pm}$, and $H_5^{\pm\pm}$ in vector boson fusion
with decays to vector boson pairs}, LHC Higgs Cross Section Working Group
public note
\href{https://inspirehep.net/literature/1400940}{LHCHXSWG-2015-001} (2015).

\end{thebibliography}
